\documentclass[a4paper,11pt]{article}
\usepackage{pos}

\usepackage{comment}
\usepackage{hyperref}
\usepackage{url}
\usepackage{multicol}
\newcommand*{\hess}{H.E.S.S.}

\title{EHT-multi-wavelength campaigns on AGN involving gamma-ray observatories}

\author{Anna Luashvili,$^{a,*}$ for the H.E.S.S. Collaboration and the EHT MWL Science Working Group}
\affiliation[a]{Centre for Space Research, North-West University, 
  Potchefstroom 2520, South Africa}

\emailAdd{anna.luashvili@obspm.fr}
\emailAdd{contact.hess@hess-experiment.eu}

\renewcommand{\thefootnote}{*}\footnotetext{Speaker}

\abstract{Since 2019, the Event Horizon Telescope (EHT) Collaboration has released the first horizon-scale images of M\,87* and Sgr\,A*, two primary EHT targets and the only systems resolved at horizon scales so far, while the innermost jet regions of a few (other) AGN have been explored at unprecedented angular resolution. EHT campaigns are accompanied by extensive multi-wavelength (MWL) observations, from radio up to high-energy (HE; $>$100\,MeV) and very-high-energy (VHE; $>$100\,GeV) $\gamma$-rays. Combining EHT's direct horizon-scale imaging and polarization power with broadband MWL light curves and spectral energy distributions (SEDs) offers a unique opportunity to investigate the origin of the variable high-energy emission, the particle acceleration processes at play in the near-horizon plasma, and the disc-jet connection in general. \hess\ has actively participated in these campaigns, along with other VHE $\gamma$-ray observatories. This contribution summarizes the lessons learned from past campaigns on M\,87 and the archetypal blazar 3C\,279, with an emphasis on their (V)HE $\gamma$-ray behaviours. The April 2017 3C\,279 campaign combined $\sim$20\,$\mu$as EHT imaging with an extensive MWL data set, in which a core flux increase was seen, consistent in time with a superluminal knot ejection and a record optical--UV flaring event in late March. A turbulent multi-zone jet model reproduces much of this behaviour, although alternative mechanisms remain possible. For M\,87, multi-year EHT observations are now available and span very different $\gamma$-ray states of the source, from the historically low state of 2017 to the VHE $\gamma$-ray flare of 2018. M\,87 and 3C\,279 are known for bright VHE $\gamma$-ray flares, and 3C\,279 has shown some of the brightest HE $\gamma$-ray flares observed with \textit{Fermi}-LAT. Together, they provide a valuable foundation for population studies of the growing sample of EHT-MWL targets.}

\FullConference{High Energy Astrophysics in Southern Africa 2026 (HEASA2026)\\
29 September - 2 October, 2026\\
South African Astronomical Observatory, Cape Town, South Africa\\}

\begin{document}
\maketitle

\section{Introduction}
The location and mechanism of production of the HE and VHE $\gamma$-ray emission in AGN, as well as the origin of their variability, remain debated. $\gamma$-ray telescopes cannot directly resolve the emission regions. The state-of-the-art direct imaging power of the EHT, which probes horizon-scale structures or innermost jet regions, therefore offers a unique opportunity to shed light on their origin. 

The EHT is a global very long baseline interferometry (VLBI) network operating at 230\,GHz (1.3\,mm). Its angular resolution of $\sim$20\,$\mu$as corresponds to only a few Schwarzschild radii ($R_S$) for M\,87* and Sgr\,A* \cite{EHT_Collaboration_2019_M87_results, EHT_Collaboration_2022_SgrAst}. Polarimetric imaging also gives access to the magnetic field structure close to the horizon \cite{EHT_Collaboration_2021_M87_pol, EHT_Collaboration_2024_SgrA_pol}. For several other targets, the EHT has imaged the innermost jet regions, closer to the black hole (BH) than ever before (e.g. \cite{Roder_2025}), where the rapidly variable $\gamma$-ray emission is thought to originate.

The extensive quasi-simultaneous MWL coverage accompanying EHT observations permits multi-band correlation studies and constrains broadband emission properties of the targets. The main objective of joint EHT-MWL campaigns is to link any change in the high-energy flux, or the lack of it, to structural evolution in the near-horizon accretion flow or at the jet base. \hess\ \cite{Puehlhofer_2024}, MAGIC \cite{Aleksic_2016} and VERITAS \cite{Holder_2006} actively contribute to these campaigns, whenever visibility and technical conditions allow (e.g. \cite{Algaba_2021, Algaba_2024, Principe_2026_3C279_2017_EHT_MWL}). 

Here, I focus on the role of \hess\ in  EHT-MWL campaigns and on the main findings for two central targets: the radio galaxy M\,87 (Section~\ref{sec:M87}) and the flat-spectrum radio quasar (FSRQ) 3C\,279 (Section~\ref{sec:3C279}). For each, the main results of past campaigns and (V)HE behaviour are summarized, and future prospects are also discussed (Section~\ref{sec:additional_targets}).

\section{\hess}

\hess\ is a hybrid Imaging Atmospheric Cherenkov Telescope (IACT) array, located in the Khomas Highlands in Namibia, at an altitude of 1800\,m (see e.g. \cite{Puehlhofer_2024}). Four 12\,m Cherenkov telescopes arranged on a square of 120\,m side length have been observing the southern VHE $\gamma$-ray sky since 2004. In 2012, a fifth 28\,m Cherenkov telescope, the largest ever built, was added to the centre of the array. It lowers the energy threshold of the system to a few tens of GeV energies, which is particularly important for sources with steep VHE spectra, such as 3C\,279. 

As the only IACT array currently operating in the southern hemisphere, \hess\ plays a major role for southern targets and especially for the Galactic Centre, which is relevant for EHT campaigns on Sgr\,A* (although the association of the central VHE source to Sgr\,A* remains uncertain). Moreover, the fastest, $\sim$daily variability of M\,87 can only be characterized at VHE $\gamma$-rays, as the source is too faint in the \textit{Fermi}-LAT band \cite{Atwood_2009, Ballet_2023_4FGL_DR4} to be probed on such short timescales. The participation of \hess\ alongside MAGIC and VERITAS ensures optimal observation cadence for the investigation of night-to-night and also intra-night VHE variability (especially for bad weather or technical loss situations affecting one or several sites).

\section{M\,87} \label{sec:M87}

\begin{figure}[htbp]
    \centering
    \includegraphics[width=0.98\linewidth]{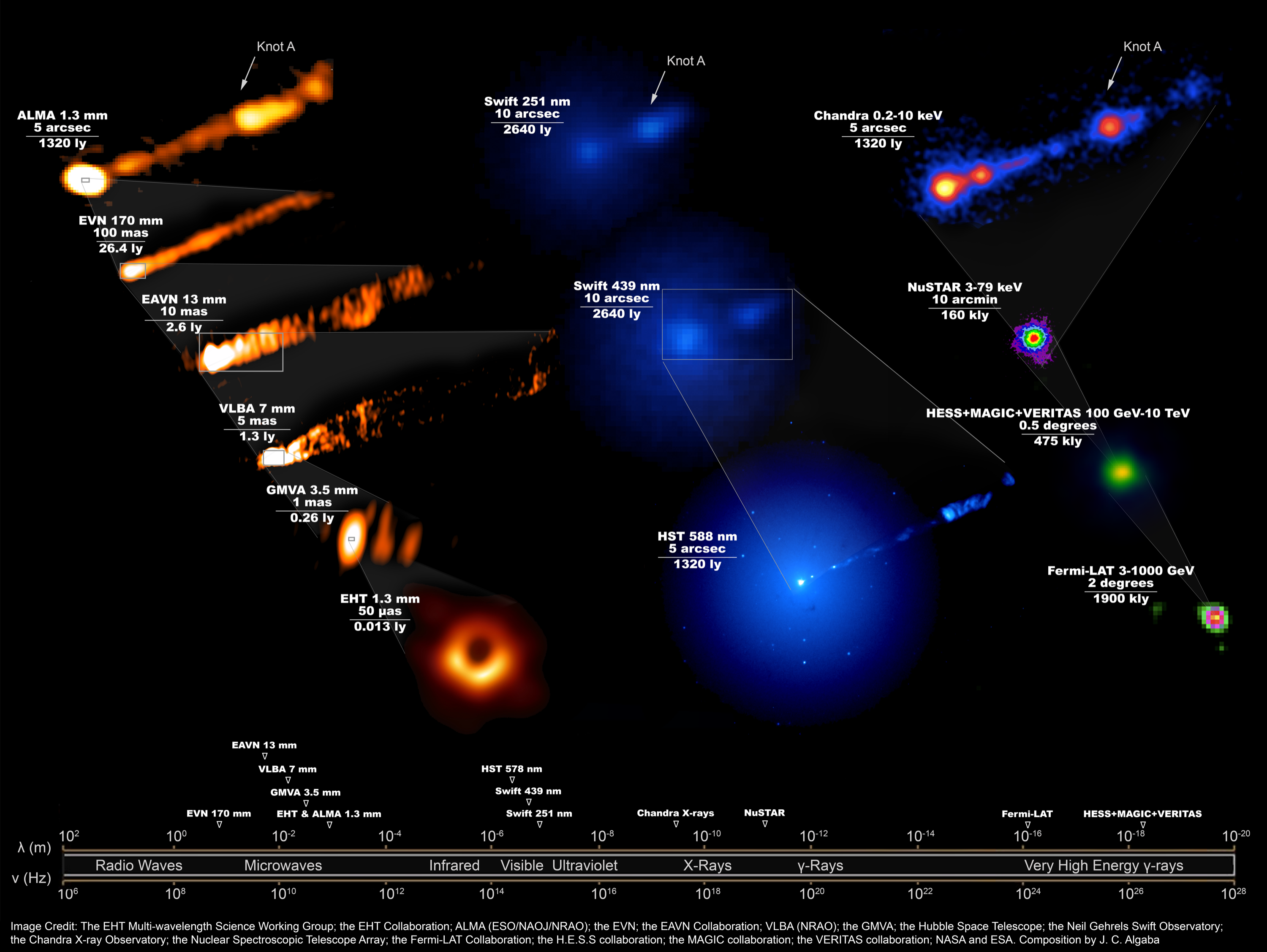}
    \caption{Composite image of M\,87 across the entire electromagnetic spectrum, obtained during the historic EHT-MWL campaign on the source in 2017 \citep{Algaba_2021}. Credit: EHT Multi-wavelength Science Working Group, composition by Juan Carlos Algaba (full credit in the bottom of the image).}
    \label{fig:M87_composite_jet_imaging}
\end{figure}

M\,87 is a giant elliptical galaxy at the centre of the Virgo cluster, at a distance of $\sim$17\,Mpc. Its proximity, large BH mass $(6.5 \pm 0.7)\times10^9\,M_{\odot}$ \cite{EHT_Collaboration_2019_M87_results}, and its bright and well resolved jet make it a unique laboratory for directly studying the disc-jet connection. The near-horizon turbulent plasma flows, the innermost and large-scale jet structures can be probed in great detail, as illustrated in Fig.\,\ref{fig:M87_composite_jet_imaging}. They are all possible sites of particle acceleration up to the highest energies. With an angular resolution of $\sim$0.1$^\circ$, corresponding to $\sim$30\,kpc at the distance of M\,87, VHE $\gamma$-ray instruments cannot localize the emitting zone(s) (Fig.~\ref{fig:M87_composite_jet_imaging}).

\subsection{Twenty years of VHE flares and puzzles}

M\,87 was the first radio galaxy to be detected at VHE. Following a $\sim$4.1$\sigma$ excess with HEGRA \citep{Aharonian_2003_HEGRA_M87}, and upper limits from Whipple \cite{Le_Bohec_2004_Whipple}, \hess\ achieved the first significant detection with data taken in 2003–2006 \cite{Aharonian_2006_Science_M87}. Not only did this give rise to a whole new family of VHE emitters, but the rapid TeV variability ($\simeq$2\,days) in 2005 was particularly puzzling, as it constrained the size of the emitting region through causality argument to a few $R_S$, i.e. to the immediate vicinity of the central supermassive black hole (SMBH), assuming moderate Doppler factors for a jet viewed at $\sim$(15 -- 25)$^\circ$.

Close in time to the 2005 TeV flare, Chandra detected a major X-ray outburst from the HST-1 knot $\sim$0.8$''$ from the core \cite{Aharonian_2006_Science_M87}, which by far outshone the core. Based on Very Long Baseline Array (VLBA) detections of superluminal features in HST-1 and a simultaneous peak in multi-band flux and polarization, \cite{Cheung_2007} proposed that the 2005 VHE emission originated in compact sub-regions within HST-1 (see \cite{Hada_2024_review} for a review). This would place the $\gamma$-ray emitter at a de-projected distance of $\geq$120\,pc from the BH, i.e. several $10^5\,R_\mathrm{S}$, much further out than initially suggested \cite{Aharonian_2006_Science_M87}. However, this scenario requires energy to be transported to HST-1 via an exceptionally narrow jet, given the small emission region implied by the fast variability. This argument was already raised against the HST-1 origin in \cite{Aharonian_2006_Science_M87}. Therefore, the core remains the most plausible origin, and the Chandra core light curve might have shown some variability, possibly masked by the dominance of HST-1 at the time \cite{Abramowski_2012, Algaba_2024}.

Later in 2007, VERITAS confirmed the VHE emission and their study of the VHE - X-ray correlation also disfavoured HST-1 
\cite{Acciari_2008_M87_VERITAS}. In 2008, MAGIC detected an even faster ($\sim$1\,day) flare, again attributed to the core, as the X-ray flux from HST-1 was very low, while that of the core was at its maximum \cite{Albert_2008_M87_MAGIC, Abramowski_2012}. More direct evidence came from 43\,GHz VLBA monitoring, at a resolution of a few tens of $R_\mathrm{S}$, which revealed a significant brightening in the radio core, and not of HST-1, lasting up to two months after the 2008 VHE flare \cite{Acciari_2009_M87_Science}.

In 2010, joint \hess, MAGIC and VERITAS observations caught a well sampled, major VHE $\gamma$-ray flare of M\,87, with an asymmetric profile and a decay time as short as (0.611 $\pm$ 0.080)\,d \cite{Abramowski_2012}, once more pointing towards the BH vicinity. Again, HST-1 was faint in X-rays while the Chandra core region was variable. Unlike the 2008 flaring event, only a moderate increase of the 43\,GHz core was reported \cite{Hada_2012}, although a poor observing cadence should also be noted.

A different behaviour was seen in VERITAS observations in 2012, showing an elevated VHE state, variable on weekly to monthly timescales \cite{Beilicke_2012}. Interestingly, contemporaneous early EHT observations at 1.3\,mm showed no significant change at the jet base \cite{Akiyama_2015}, whereas 22 and 43\,GHz VLBI data revealed a strong brightening of the radio core, with HST-1 remaining dim \cite{Hada_2014}. The frequency-dependent time lags pointed to a new component emerging from the jet base, placing the VHE emission within $\sim$56\,$R_\mathrm{S}$ of the BH, consistent with the $\sim$20--60\,$R_\mathrm{S}$ constraint of \cite{Akiyama_2015}. 

More recently in 2022, LHAASO \cite{Cao_2022} detected a VHE flare, with rise and decay times of $\sim$1--2\,days, and extended the spectrum up to $\sim$20\,TeV \cite{LHAASO_2024_M87_flare_detection}. 

Overall, similar variability timescales and the lack of VHE spectral variability suggest a common physical origin for VHE flares, although neither a common MWL behaviour nor the underlying mechanism could be identified so far \cite{Abramowski_2012, Algaba_2024}. EHT-MWL campaigns provide a unique opportunity to identify them.

\subsection{Physical origin of high energy emission in M\,87}

Standard one-zone leptonic models with reasonable Doppler factors tend not to reproduce the broadband SED of M\,87, as they tend to underestimate the HE emission, due to insufficient soft photon fields for inverse-Compton scattering. Proposed alternatives include decelerating and spine-sheath jet models \cite{Georganopoulos_2005, Ghisellini_2005}. The latter was used by the MAGIC Collaboration to describe the low (2005-2007) state in the core region, at $\sim$100-1000\,$R_\mathrm{S}$ from the central engine, with parameters similar to those of the high state, implying the same physical origin \cite{Aleksic_2012}. In the multi-blob model \cite{Lenain_2008}, the extended jet represents the radio-to-UV emission, while compact blobs produce the VHE $\gamma$-rays, which can explain why X-ray and VHE flares can sometimes occur together without any change at lower frequencies. Other possible mechanisms include magnetic reconnection \cite{Giannios_2010} and hadronic processes \cite{Reimer_2004}. Magnetospheric scenarios are also plausible \cite{Neronov_Aharonian_2007},  since M\,87 accretes in a radiatively inefficient regime, so the photon field near the SMBH is weak and VHE $\gamma$-rays can escape from the central region. EHT-MWL campaigns offer a unique possibility to distinguish those scenarios and encourage further modelling efforts, as illustrated in Fig.\,\ref{fig:M87_publication_count} by the rapid rise in the number of publications on the source since the release of the first EHT image \cite{EHT_Collaboration_2019_M87_results}.

\subsection{EHT-MWL campaigns on M\,87}
\begin{figure}[htb]
    \centering
    \begin{minipage}[t]{0.60\linewidth}
        \centering
        \includegraphics[width=\linewidth]{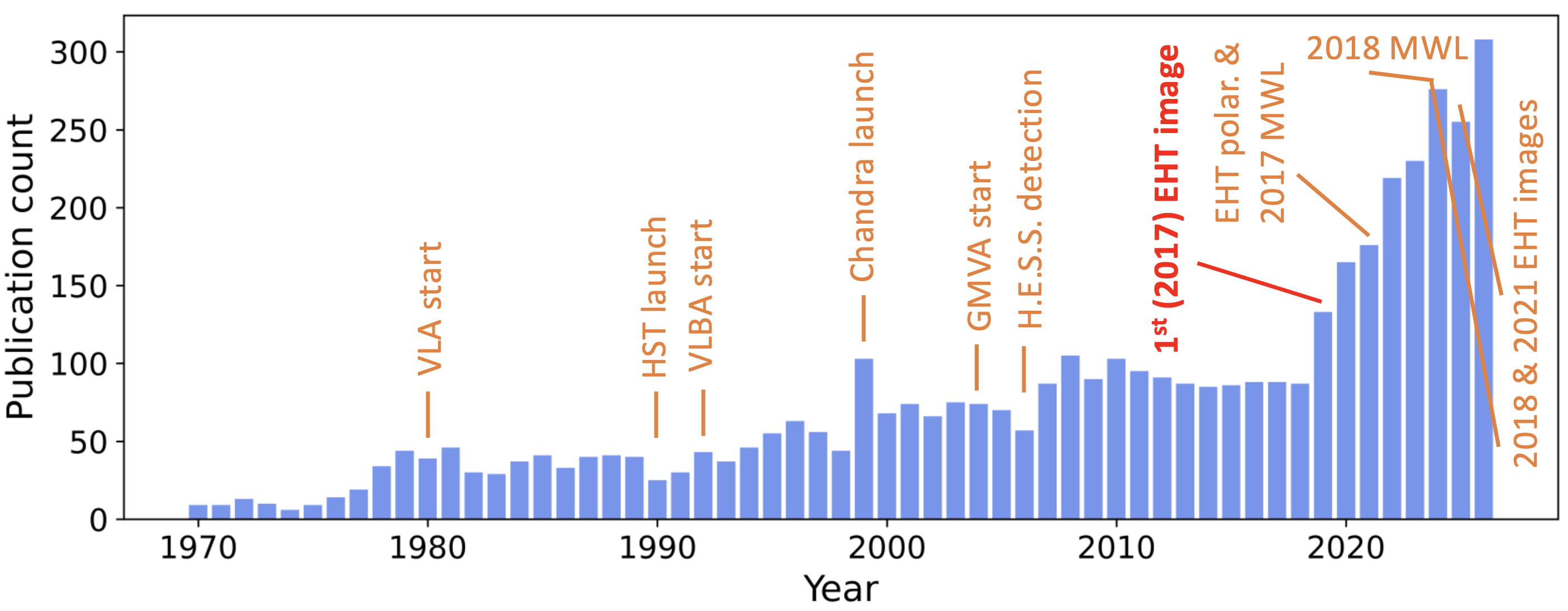}
        \caption{Yearly evolution of publications, including the target name "M\,87" in the title, abstract or keywords, retrieved from the \href{https://ui.adsabs.harvard.edu/}{NASA Astrophysics Data System}.}
    \label{fig:M87_publication_count}
    \end{minipage}\hfill
    \begin{minipage}[t]{0.38\linewidth}
        \centering
        \includegraphics[width=\linewidth]{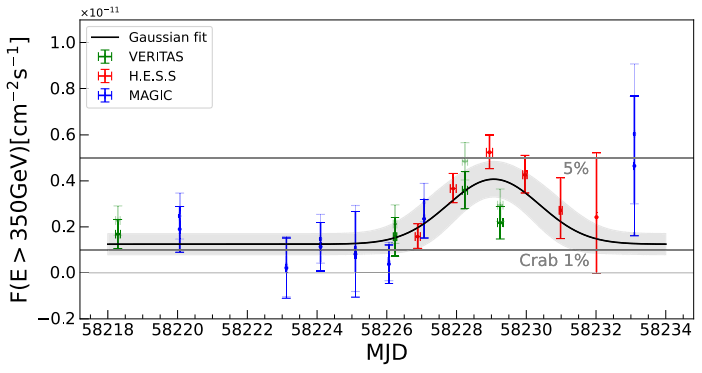}
        \caption{M\,87 VHE $\gamma$-ray flare detected during the 2018 EHT-MWL campaign. Figure reproduced from \cite{Algaba_2024}.}
        \label{fig:M87_2018_VHE_flare}
    \end{minipage}
\end{figure}

The 2017 EHT-MWL campaign \cite{Algaba_2021} spanned 16 orders of magnitude in frequency and 8 in spatial scales (Fig.~\ref{fig:M87_composite_jet_imaging}), probing the stratified radio jet down to its base with GMVA (Global Millimeter VLBI Array), and to the horizon-scales with the EHT at $\sim$20\,$\mu$as (a few $R_S$). MWL constraints combined with the EHT images ruled out many general relativistic magnetohydrodynamic models. Even in the historically low state in 2017, a single-zone leptonic model could not simultaneously describe mm EHT and high-energy constraints \cite{Algaba_2021}. On the contrary, the 2018 EHT--MWL campaign \cite{Algaba_2024} caught the first VHE $\gamma$-ray flare since 2010 \citep{Abramowski_2012}, with VHE variability timescale of a few days (Fig.~\ref{fig:M87_2018_VHE_flare}), and a high X-ray flux, while the radio and mm core fluxes were consistent between 2017 and 2018. Both campaigns \cite{Algaba_2021, Algaba_2024} showed that more elaborate, stratified jet models are needed.

A single, one to two weeks long EHT campaign only provides a snapshot of the accretion flow, as the orbital period at the innermost stable circular orbit of M\,87* ranges from about a week to a few months, depending on the BH spin and prograde/retrograde rotation. Multi-year EHT observations of M\,87 in 2017, 2018 and 2021\footnote{The 2021 observations benefited from improved baseline coverage, thanks to the addition of the Kitt Peak Telescope and the NOEMA array to the EHT network.}~\cite{EHT_Collaboration_2025_M87_multiyear} now allow year-to-year variability studies. All three years reported a stable diameter of the bright asymmetric ring, $(43.9 \pm 0.6)\,\mu$as, but its azimuthal brightness distribution, total intensity and linear polarization significantly evolved over the years, as expected for a stochastic accretion regime. Moreover, the linear polarization fraction in the brightest southern feature peaked much higher in 2017 ($\sim$15\%), than in 2018 and 2021 ($\sim$5\%) and the helicity of the linear polarization pattern flipped in 2021, possibly associated with changes in the magnetic-field structure of the accretion flow. Also, between 2017 and 2018, the brightest part of the ring shifted by about 30$^\circ$~\cite{EHT_Collaboration_2024_M87_2018_image}, and the direction of the inner pc-scale jet changed similarly \cite{Algaba_2024}, which points to a link between the ring and the jet further out (perhaps due to precession of the jet base \cite{Cui_2023}). The 86\,GHz observations with the expanding  GMVA network now resolve both the ring and the start of the jet in a single image \cite{Lu_2023}, which can help better connect these spatial scales.

Interestingly, the 2018 EHT image, obtained quasi-simultaneously with the VHE flare, looks very similar to the 2021 image \cite{EHT_Collaboration_2025_M87_multiyear}, for which no significant VHE variability has been reported (e.g. \cite{Molero_2023}), suggesting that the highest energy emission could come from a region different from the plasma that dominates the horizon-scale mm image. More coordinated observations and denser monitoring are necessary to pin down the origin of the VHE emission, which is now possible with exceptionally high-cadence EHT and MWL observations, during so-called "movie campaigns" (e.g. \cite{EHT_Collaboration_2024_future_prospects_movie_campaigns_expanding_array}). \hess\ actively participated in such a campaign in 2026. The first EHT image of M\,87 from this campaign was recently released \cite{EHT_Collaboration_2026_single_epoch_research_notes}, showing an asymmetric ring structure which persists across years. With observations every few days over 2 -- 3 months, which maximizes our chances of catching a VHE/MWL flare, we will for the first time be able to cross-correlate VHE $\gamma$-ray and multi-band variability with structural changes in the horizon scale accretion regime and polarization properties. 

\section{3C\,279} \label{sec:3C279}
\subsection{An intriguing VHE-emitting blazar}
The famous quasar 3C\,279 (z = 0.536) was one of the first blazars detected at HE by EGRET \cite{Hartman_1992} and the first FSRQ to be detected at VHE $\gamma$-rays with MAGIC \cite{MAGIC_Collaboration_2008_3C279}. Although it is one of the most extensively studied blazars, it remains poorly understood. Its MWL emission often shows chaotic variability, occasional orphan flares and extreme optical polarization changes, that standard one-zone models fail to explain (e.g., \cite{Abdo_2010}). 3C\,279 exhibits complex jet dynamics, with superluminal plasma components ejected over the years\footnote{\url{https://www.cv.nrao.edu/MOJAVE/animated/1253-055.U.p.mp4}}~(e.g. \cite{Lister_2019, Lister_2021}), whose relation to higher-energy emission, if any, remains unclear.

\hess\ first detected 3C\,279 in 2015, following a \textit{Fermi}-LAT alert reporting the highest daily flux ever recorded from the source \cite{HESS_Collaboration_2019}. No intra-night variability was seen in the single night of detection, but the MWL behaviour was already too complex for one-zone lepto-hadronic model interpretations. Based on the opacity arguments, \cite{HESS_Collaboration_2019} placed the VHE-emitting region at $r\, \gtrsim 1.7 \times 10^{17}\,\rm{cm}$ ($\sim$ 0.05\,pc) from the BH. Later, 3C\,279 was found very active at (V)HE $\gamma$-rays and at lower energies as well, and the first \hess\ flares of the source were detected in January and June 2018 \cite{Luashvili_2026} (brighter than the 2015 flux ($>$100\,GeV) seen with \hess, but fainter than the MAGIC-detected 2006 state \cite{MAGIC_Collaboration_2008_3C279}). Surprisingly, the January 2018 \hess\ flare was detected approximately one week after the \textit{Fermi}-LAT peak, when the HE flux was already much lower, whereas in June 2018, the \hess\ light curve covered the entire decay phase of the \textit{Fermi}-LAT flare, with a similar temporal profile.

The EHT resolution of $\sim$20\,$\mu$as corresponds to a projected transverse scale of $\sim$0.13\,pc for 3C\,279, or $\sim$1700\,$R_S$ for $M_\mathrm{BH} = 8 \times 10^{8}\,M_\odot$. This does not resolve the compact emission region implied by HE $\gamma$-ray variability on timescales of a few minutes \cite{Ackermann_2016, Shukla_Mannheim_2020}. This region is estimated to lie a few hundred $R_S$ from the BH (following the causality argument in a conical jet \cite{Ackermann_2016}), or $\sim$0.48\,pc ($\sim$$10^{4}$ gravitational radii ($\,r_\mathrm{g}$), constrained by the absence of internal absorption \cite{Shukla_Mannheim_2020}) in the magnetic reconnection scenario, where the minute-scale variability arises from plasmoids much smaller than the jet cross-section. At small viewing angles, the EHT beam extends over a few parsecs along the jet, so the aforementioned distance scales remain unresolved by the EHT. Still, the EHT probes the innermost jet of the source, which is inaccessible to longer-wavelength VLBI, therefore offering a unique opportunity to identify the (V)HE emission zone(s).

\subsection{Inner jet morphology of 3C\,279}
\begin{figure}
    \centering
    \includegraphics[width=0.8\linewidth]{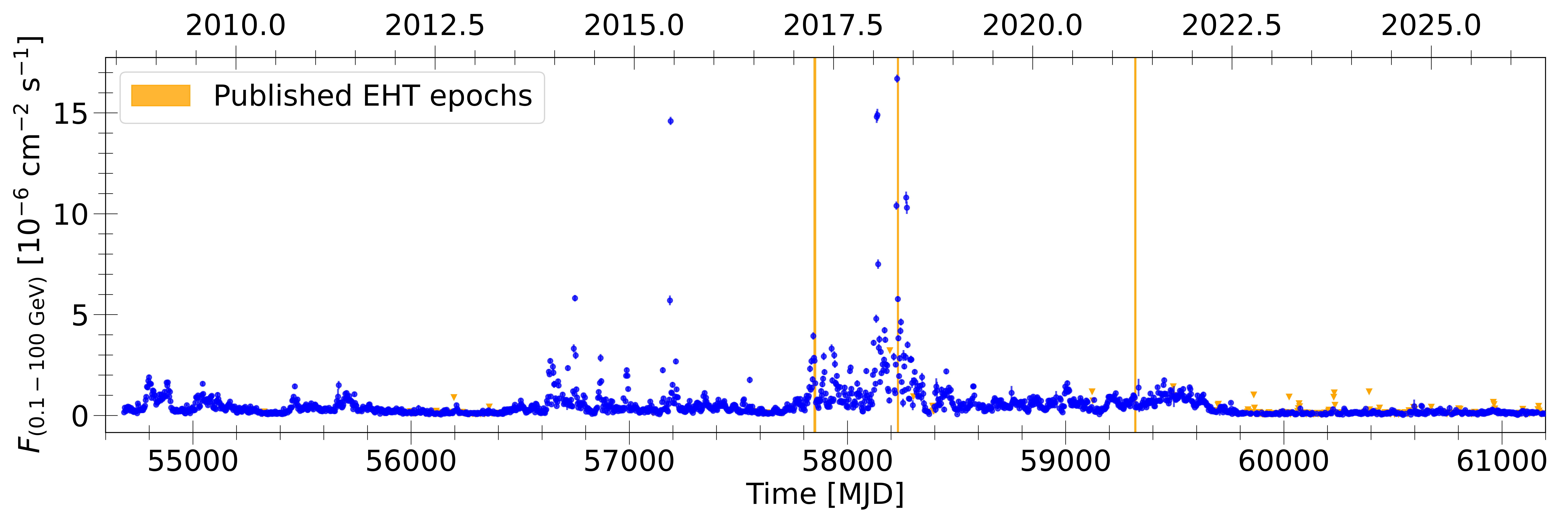}
    \caption{3C\,279 \textit{Fermi}-LAT weekly-binned light curve retrieved from the \href{https://fermi.gsfc.nasa.gov/ssc/data/access/lat/LightCurveRepository/}{Light Curve Repository} \cite{Abdollahi_2023}. The periods covered by published EHT observations of 3C\,279 are highlighted in yellow, in 2017, 2018 and 2021.}
    \label{fig:3C279_Fermi_LCR_plot}
\end{figure}

3C\,279 benefits from multi-year EHT coverage, as a primary calibrator for M\,87* EHT observations. The 2017 EHT images of 3C\,279 revealed a multi-component nuclear structure \cite{Kim_2020}: a bright northern core (C0), elongated roughly perpendicular to a southern component (C1), which is aligned with the longer wavelength VLBI jet direction. The overall morphology remained consistent over the four observing days, but the total brightness varied and multiple components with non-radial relativistic motion were reported. The ones in C1 were moving in the same VLBI jet direction, whereas two components in the C0 nucleus evolved in perpendicular directions at apparent speeds of $\sim$15$c$ and $\sim$20$c$. This was interpreted as a sign of travelling shocks or instabilities in a bent or rotating jet. Combining 2011 (proto-EHT), 2017 and 2021 data \cite{Mueller_2026} confirmed the sub-pc morphology with the most detailed image of the inner jet to date, obtained with the largest EHT network published so far. The elongated core, roughly perpendicular to the large-scale jet, seems to be an intrinsic characteristic of 3C\,279. The authors inferred a bulk Lorentz factor $\Gamma \gtrsim 10$ within $\sim$5000 $r_g$ of the jet base, a prominent downstream recollimation shock, and bending of the jet towards the observer on sub-pc scales. Interestingly, the jet position angle significantly varied between 2017 and 2021, which coincided with very different $\gamma$-ray states: a moderate HE flare and an apparently quiescent phase in the 2017 and 2021 campaigns, respectively (Fig.\, \ref{fig:3C279_Fermi_LCR_plot}).

At a similar resolution to EHT, but at 22\,GHz, the \textit{RadioAstron} space-VLBI mission, with baselines of up to 8 Earth diameters, revealed a very detailed filamentary jet structure in March 2014 \cite{Fuentes_2023}. The observations suggest instabilities in a kinetically dominated flow, with a helical magnetic field, where fast $\gamma$-ray variability could arise from differential Doppler boosting (as also invoked for the exceptional event in \cite{Abdo_2010}), instead of common shock-in-jet scenarios (see \cite{Fuentes_2023} and references therein). Surprisingly, the filaments are absent from more recent \textit{RadioAstron} observations \cite{Toscano_2025}, taken around the peak of one of the brightest \textit{Fermi}-LAT flares of the source in January 2018, followed by the VHE $\gamma$-ray re-detection and flaring \cite{Luashvili_2026}. In contrast, the 2014 observations coincided with a moderate HE $\gamma$-ray state, and \hess\ observations resulted in non-detection (although the observations were separated by several weeks).

\subsection{EHT-MWL campaigns on 3C\,279}

In April 2017, the first extensive EHT-coordinated MWL campaign was carried out on 3C\,279, from radio to VHE $\gamma$-rays \cite{Principe_2026_3C279_2017_EHT_MWL}, shortly after the record optical-UV flare of late March 2017 \cite{Luashvili_2026, Principe_2026_3C279_2017_EHT_MWL}. \hess\ and MAGIC observations resulted in non-detections, and none of the four EHT sessions had strictly simultaneous VHE or X-ray overlap. The EHT sessions covered the peak and decay of a HE flare and a quiescent phase. During this period, the flux of the stationary component (C0-0) roughly doubled, while C0-1 faded and C0-2 brightened, and the optical polarization degree and angle strongly varied. The SED of 10 April was modelled with the Turbulent Extreme Multi-Zone model \cite{Marscher_2014}. In this model, C0-0 is a standing conical shock $\sim$ 1\,pc from the BH, and turbulent plasma cells passing through it are compressed and produce fast $\gamma$-ray flares and strong polarization fluctuations. This is the first time that EHT and broadband constraints have been applied simultaneously to model the source.
The model reproduces the overall behaviour, but alternative scenarios cannot be ruled out. A moving shock-in-jet scenario is supported by a superluminal knot in 43\,GHz VLBA data, ejected on 2 April 2017 ($\pm$13\,days), with one of the highest apparent speeds ever reported for 3C\,279 ($(25 \pm 2)c$). Magnetic reconnection also remains possible \cite{Giannios_2013}~(strongly suggested for the major HE $\gamma$-ray event in April 2018 \cite{Shukla_Mannheim_2020}).

The 2nd campaign on 3C\,279 (21-25 April 2018 \cite{Principe_2025_ICRC_proceedings}) was conducted less than a week after \textit{Fermi}-LAT detected a major HE $\gamma$-ray flare. Its peak-in-peak structure and flux doubling timescales of $\sim$8 minutes favoured magnetic reconnection over a shock-in-jet scenario \cite{Shukla_Mannheim_2020}. During the same period, MAGIC reported a high VHE state of 3C\,279 \cite{Mirzoyan_ATel11545}, but no \hess\ observations were taken on this source, since the array was observing M\,87, which was itself flaring during the 2018 EHT-MWL campaign \cite{Algaba_2024}. The full 2018 MWL picture will constrain the source properties close in time with this extreme HE $\gamma$-ray episode, and allow a comparison with 2017. 

Additional, higher-cadence observations are needed to investigate any potential link between the inner jet structures imaged at mm wavelengths and the highest energy emission in 3C\,279. This may soon be possible, as 3C\,279 is observed as a calibrator, especially during the dense M\,87 movie campaign. This intriguing source could also benefit from a dedicated movie campaign.

\section{A few other promising targets for future observations}  \label{sec:additional_targets}

Several other targets are promising for future EHT-MWL studies with \hess\ and potentially other IACTs as well. Centaurus\,A is the closest radio galaxy, where \hess\ has already resolved VHE $\gamma$-ray emission extended along the kpc-scale jet \cite{HESS_Collaboration_2020_CenA}. Its jet base was resolved with the EHT \cite{Janssen_2021_EHT_CenA}, showing an asymmetrically edge-brightened structure at about a few hundred $R_S$, with a dim counter-jet, remarkably similar to the inner jet of M\,87, despite a large difference between their BH masses. Together, \hess\ and EHT observations offer a rare opportunity to directly study the particle acceleration in Cen\,A from the jet base to kpc scales.

Another intriguing FSRQ PKS\,1510$-$089 (z = 0.361) is in the list of EHT targets\footnote{\url{https://www.mpifr-bonn.mpg.de/announcements/2022/2}}. Interestingly, its HE $\gamma$-ray and optical fluxes suddenly dropped between 2021 and 2022, while the optical polarization vanished and the VHE $\gamma$-ray and X-ray fluxes remained at similar levels \cite{HESS_Collaboration_2023_PKS1510}. This behaviour and modelling results suggested the existence of at least two emission zones, one close to and one far from the BH. Although the inner zone that faded would remain unresolved by the EHT, the far-away steady VHE zone, located at a few to $\sim$10\,pc from the BH could potentially be resolved, or at least traced via flux variability in a larger core component.

Recently published EHT observations of the binary SMBH candidate OJ\,287 \cite{Gomez_2026} reveal extreme and rapid changes on timescales of days both in morphology and polarization, in a twisted jet structure. Interestingly, VERITAS detected a VHE $\gamma$-ray flare shortly before the EHT campaign \cite{Acharyya_2024_OJ287_VHE_flare}. Extending such EHT observations to other binary SMBH candidates with quasi-periodic $\gamma$-ray modulation (e.g. \cite{Penil_2020})
and to the larger population of VHE-emitting blazars, would reveal whether
there is a common inner-jet variability pattern potentially driving the occasional (V)HE flaring activity in these sources.



\section{Conclusion and Outlook}
The EHT-MWL campaigns conducted on M\,87 and 3C\,279 showed that the link between jet base structures and (V)HE $\gamma$-ray variability remains elusive, motivating additional, denser coordinated monitoring efforts. 

The EHT network is expanding with the 15\,m Africa Millimetre Telescope (AMT; \cite{Backes_2019}), expected to join the EHT network around 2028, initially from the \hess\ site, which will fill the large gap in the east-west coverage over Africa and will considerably improve dynamical imaging performance, especially for Sgr\,A* movies \cite{La_Bella_2023}. Since EHT campaigns use only a small fraction of the year, AMT will also enable dense mm-band monitoring of southern VHE $\gamma$-ray sources, which remains sparse and can provide valuable constraints on emission models. Moreover, the proposed Black Hole Explorer (BHEX; \cite{Johnson_2024}), a space VLBI mission, would extend baselines beyond the Earth's diameter, reaching an angular resolution of a few $\mu$as, permitting narrow photon ring images.

The number of MWL facilities involved in coordinated campaigns is also increasing. JWST has joined recent EHT-MWL campaigns, which is especially relevant for Sgr\,A*, given its frequent IR flaring. The four Large-Sized Telescopes \cite{Abe_2023_LST} completed at CTAO-North in 2026 will provide high sensitivity and denser VHE coverage. 
High-energy polarimetry with IXPE \cite{Weisskopf_2022} (and the future eXTP \cite{Zhang_2025} and COSI \cite{Tomsick_2023}) could probe the magnetic field structure where particles are freshly accelerated and help discriminate between acceleration and radiation scenarios (although limited angular resolution complicates this for M\,87 for example, as none of these instruments can resolve the core from the kpc-scale knots).

Finally, a complete theoretical framework that simultaneously reproduces the EHT images and polarization, the inner jet dynamics and the broadband MWL properties is still lacking. The extensive datasets released by the EHT Collaboration and MWL partners will encourage further theoretical efforts, in parallel to observations.

\begin{multicols}{2}

\end{multicols}

\end{document}